\documentclass[letterpaper, 10 pt, conference]{ieeeconf}

\IEEEoverridecommandlockouts                      

\usepackage{cite}
\usepackage{amsmath,amssymb,amsfonts}
\usepackage{algorithm}
\usepackage{algorithmic}
\usepackage{graphicx}
\usepackage{textcomp}
\usepackage{xcolor}
\usepackage{mathtools}
\usepackage{hyperref}
\usepackage{subcaption}
\usepackage{multirow}
\newtheorem{assumption}{Assumption}
\def\BibTeX{{\rm B\kern-.05em{\sc i\kern-.025em b}\kern-.08em
    T\kern-.1667em\lower.7ex\hbox{E}\kern-.125emX}}

\title{\LARGE \bf Distributed Cooperative Online Feedback Optimization for Floating Offshore Wind Farm Turbine Positioning Control$^{*}$}

\author{Zekai Chen$^{1}$ and Ryozo Nagamune$^{1}$
\thanks{*This work was supported by the Natural Sciences and Engineering
Research Council of Canada (NSERC) and University of British Columbia Four Year Doctoral Fellowship (4YF).}
\thanks{$^{1}$Zekai Chen and Ryozo Nagamune are with the Department of Mechanical Engineering, the University of British Columbia, Vancouver, BC V6T 1Z4, Canada {\tt\small zkaichen@student.ubc.ca, nagamune@mech.ubc.ca}}}%

\begin{document}

\maketitle
\thispagestyle{empty}
\pagestyle{empty}

\begin{abstract}
This paper presents a distributed cooperative online feedback optimization framework applied to turbine repositioning control in floating offshore wind farms. To overcome the limited practicality of centralized feedforward optimization, we first formulate the problem of deriving optimal nacelle yaw angles for each wind turbine under the online feedback optimization framework and express the global farm-level cost as the sum of local individual turbine costs. We then define the neighbors of a turbine as turbines aerodynamically coupled to it so that the partial derivative of the global cost with respect to one turbine's input can be decomposed into its own sensitivity term and the
cross-sensitivity terms associated with its neighbors. This partial derivative can then be estimated in a distributed manner and used to derive the optimal nacelle yaw angle. The proposed framework is validated in the mid-fidelity dynamic wind farm simulator on array and non-array wind farm configurations under both steady and time-varying wind conditions. Simulation results show power gains up to 30\% over the greedy baseline with dynamic regret bounded by sublinear terms and per-step computation on the order of one second, demonstrating the effectiveness and real-time feasibility of the proposed framework.
\end{abstract}

\textbf{Keywords:}
Multiagent Systems, Distributed Control, Feedback-based Optimization, Wind Farm Control

\section{Introduction} \label{sec:introduction}
Floating offshore wind energy represents a promising source of renewable energy. Compared with their fixed-bottom offshore counterparts, floating offshore wind farms~(FOWFs) can be installed in water deeper than 60 meters, where most of the global wind resource is located~\cite{chen_review_2027}. Despite the substantial potential, wind turbines in a FOWF suffer from the wake effect - upstream turbines extract energy from the incoming air, creating regions of air with reduced wind speed and higher turbulence intensity behind them. As a result, downstream turbines within these regions suffer from reduced power capture and increased structural loads~\cite{burton2011wind}. For wind farms, the wake effect can result in annual revenue losses ranging from $20\%$ to $30\%$~\cite{busby2012wind}. Therefore, mitigating the wake effect is crucial to improve the performance of FOWFs.

\begin{figure}[h!]
    \centering
    \begin{subfigure}{\linewidth}
        \centering
        \includegraphics[width=.8\linewidth]{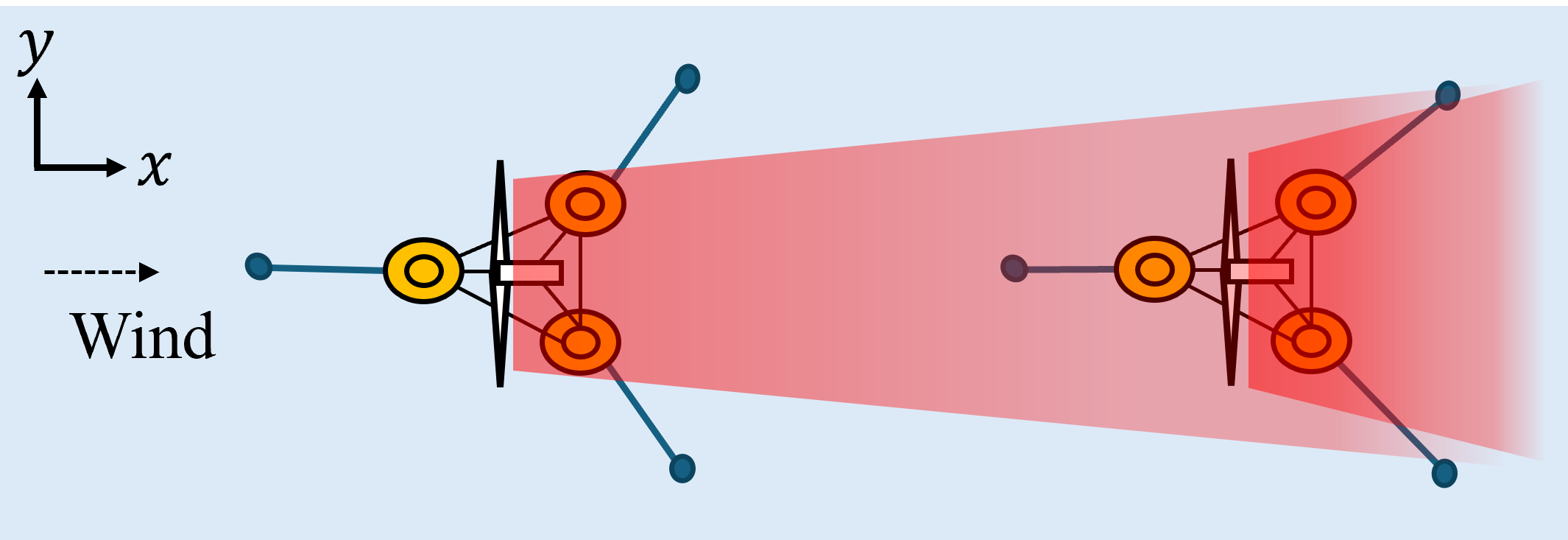}
        \caption{Before turbine repositioning control.}
        \label{fig:before}
    \end{subfigure}\\[4pt]
        \begin{subfigure}{\linewidth}
        \centering
        \includegraphics[width=.8\linewidth]{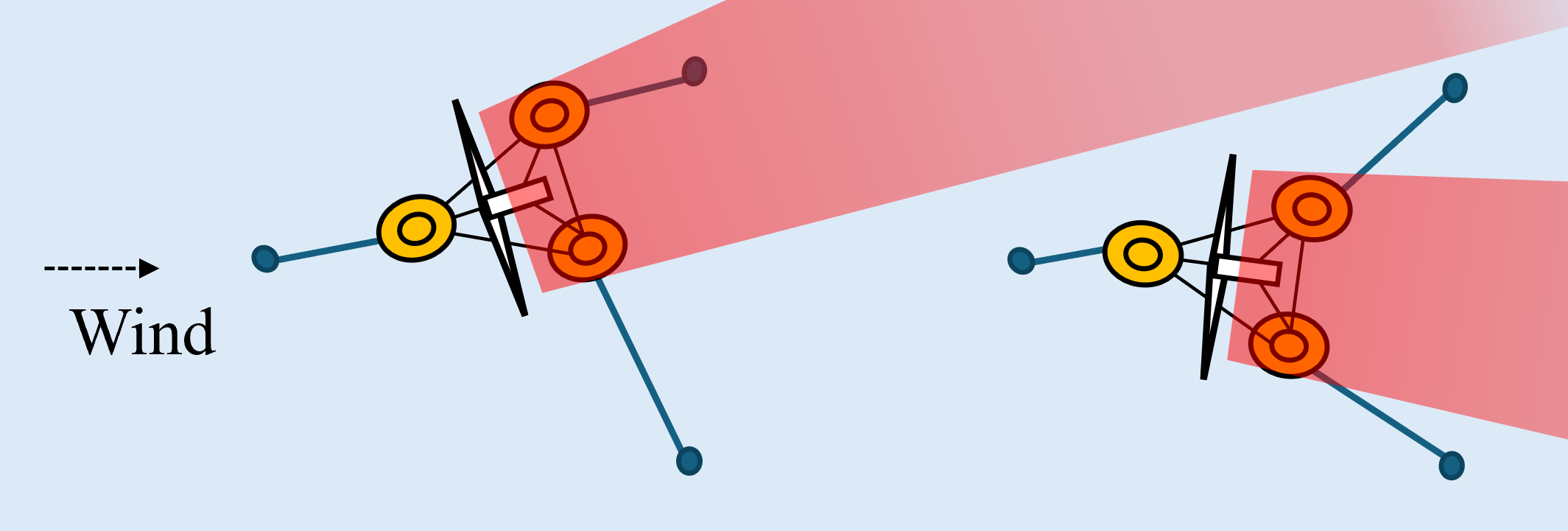}
        \caption{After turbine repositioning control.}
        \label{fig:after}
    \end{subfigure}
    \caption{Bird's-eye view of a 1-by-2 FOWF before and after turbine repositioning control. The red represents the wake generated by FOWTs.}
    \label{fig:turbrepo}
\end{figure}

To mitigate the wake effect, wind farm control strategies have been developed. Traditionally, FOWFs operate in a ``greedy'' mode, in which each turbine optimizes its own performance without accounting for the wake effect. Wind farm control shifts this to a ``cooperative'' mode, in which control systems coordinate the operation of all turbines to improve aggregate farm-level performance~\cite{kheirabadi2019quantitative, WFC_Review}. For FOWFs, the additional degrees of freedom of floating offshore wind turbines (FOWTs) enable a strategy called turbine repositioning~\cite{niu2024floating}. This strategy adjusts the positions of FOWTs during operation through control of their nacelle yaw angles, thereby reducing the overlap between the incoming wake and FOWTs' rotor disks. Figure~\ref{fig:turbrepo} provides a simple illustration of turbine repositioning control for a 1-by-2 FOWF. In the greedy case shown in Figure~\ref{fig:before}, the downstream FOWT lies fully within the wake generated by the upstream FOWT. After turbine repositioning is applied, as shown in Figure~\ref{fig:after}, the wake overlap decreases drastically.

The central problem in turbine repositioning control is to determine the optimal nacelle yaw angle for each FOWT. Several studies have investigated methods for solving this problem. The studies in~\cite{kheirabadi2019modeling, kheirabadi2020real} adopt a centralized feedforward optimization approach, where the objective function is formulated as a function of wind direction, wind speed, and nacelle yaw angles to maximize FOWF power output. A wind farm wake model is then included as an equality constraint, and the resulting nonlinear optimization problem is solved offline under various wind conditions to obtain the optimal nacelle yaw angles for all FOWTs. Similar formulations have been extended to multi-objective settings that also address objectives of minimizing wind farm fatigue load~\cite{wei2025multi, niu2025power, huang2025bi} and tracking time-varying reference power signals for grid integration~\cite{jard2025real}. Despite their contributions, controllers designed using these centralized feedforward optimization approaches are susceptible to unmodeled wake dynamics and environmental disturbances~\cite{chen_review_2027, WFC_Review}. Additionally, solving the nonlinear constrained optimization problem can be particularly challenging for large-scale FOWFs, given that the problem becomes highly nonlinear and high-dimensional~\cite{huang2025sequential}, which ultimately limits practical feasibility. Mei et al.~\cite{mei2025improving} attempted to address the limitations of feedforward optimization by adopting a dual learning and control mechanism in which real-time data are used as feedback to train a physics-based simulator. Then, the control problem was formulated as a Markov decision process and solved using deep reinforcement learning. Although this approach incorporates a feedback mechanism, it fails to address the computational challenges induced by centralized optimization. Moreover, training a deep reinforcement learning agent incurs high computational costs and requires an excessive amount of data, limiting its practical feasibility~\cite{goccmen2025data}.

Online feedback optimization~(OFO)~\cite{hauswirth2024optimization} provides a promising tool for addressing the aforementioned limitations. This method integrates optimization algorithms with dynamic systems as closed-loop controllers that drive controlled systems towards optimal steady states with minimal model dependency using real-time measurements as feedback~\cite{hauswirth2024optimization}. In contrast to conventional approaches that treat optimization algorithms as offline feedforward mechanisms, OFO guarantees closed-loop stability and robust constraint satisfaction under assumptions on the prestabilized physical plant~\cite{hauswirth2024optimization}, strong regularity of the control objectives~\cite{belgioioso2024online}, and appropriate timescale separation~\cite{hauswirth2020timescale}. For these reasons, OFO has been applied in settings such as supply chains~\cite{belgioioso2024online}, power systems~\cite{tang2017real}, and traffic systems~\cite{bianchin2021time}, among others. Wind farms are also a suitable application domain for OFO, since one of the key objectives is to maximize steady-state farm output~\cite{WFC_Review,kheirabadi2019quantitative}. Moreover, a wind farm is a multi-agent system in which the agents collaborate with one another, which further motivates solving the problem in a distributed manner.

Motivated by the above analysis, we propose a distributed cooperative online feedback optimization framework, applied to FOWF turbine repositioning control. Specifically, we first formulate the derivation of optimal nacelle yaw angles that maximize steady-state wind farm power output as an online optimization problem. We then express the global farm-level cost as the sum of the local costs of individual FOWTs, reflecting the cooperative relationship among FOWTs, and define the neighbor set of a FOWT as the set of FOWTs aerodynamically coupled to it. Consequently, each FOWT derives its optimal nacelle yaw angle using its gradient with respect to the global cost function that is estimated in a distributed manner using real-time measurements~\cite{yi2022regret, flaxman2004online}. The resulting framework is effective in handling both steady and time-varying wind conditions, while remaining computationally efficient for real-time deployment.

The contributions of this paper are summarized as follows:
\begin{itemize}
    \item We propose a distributed cooperative online feedback optimization framework for FOWF turbine repositioning control that addresses the limited practical feasibility of centralized offline feedforward optimization.
    \item We validate the proposed framework using the mid-fidelity dynamic wind farm simulator FAST.Farm~\cite{FastFarm}, considering array and non-array FOWFs under both steady and time-varying wind conditions.
\end{itemize}

The remainder of this paper is organized as follows. In Section~\ref{sec:problem}, we present the definitions and assumptions used in this work and then formulate the control problem. Section~\ref{sec:method} introduces the proposed framework, which is the main contribution. Section~\ref{sec:simulation} validates the proposed framework in numerical simulations, and Section~\ref{sec:conclusion} concludes the paper.
\section{Wind Farm Control Problem} \label{sec:problem}

\subsection{Floating Offshore Wind Farm System Description} \label{sec:systemDescription}
\begin{figure}[h!]
    \centering
    \includegraphics[width=.6\linewidth]{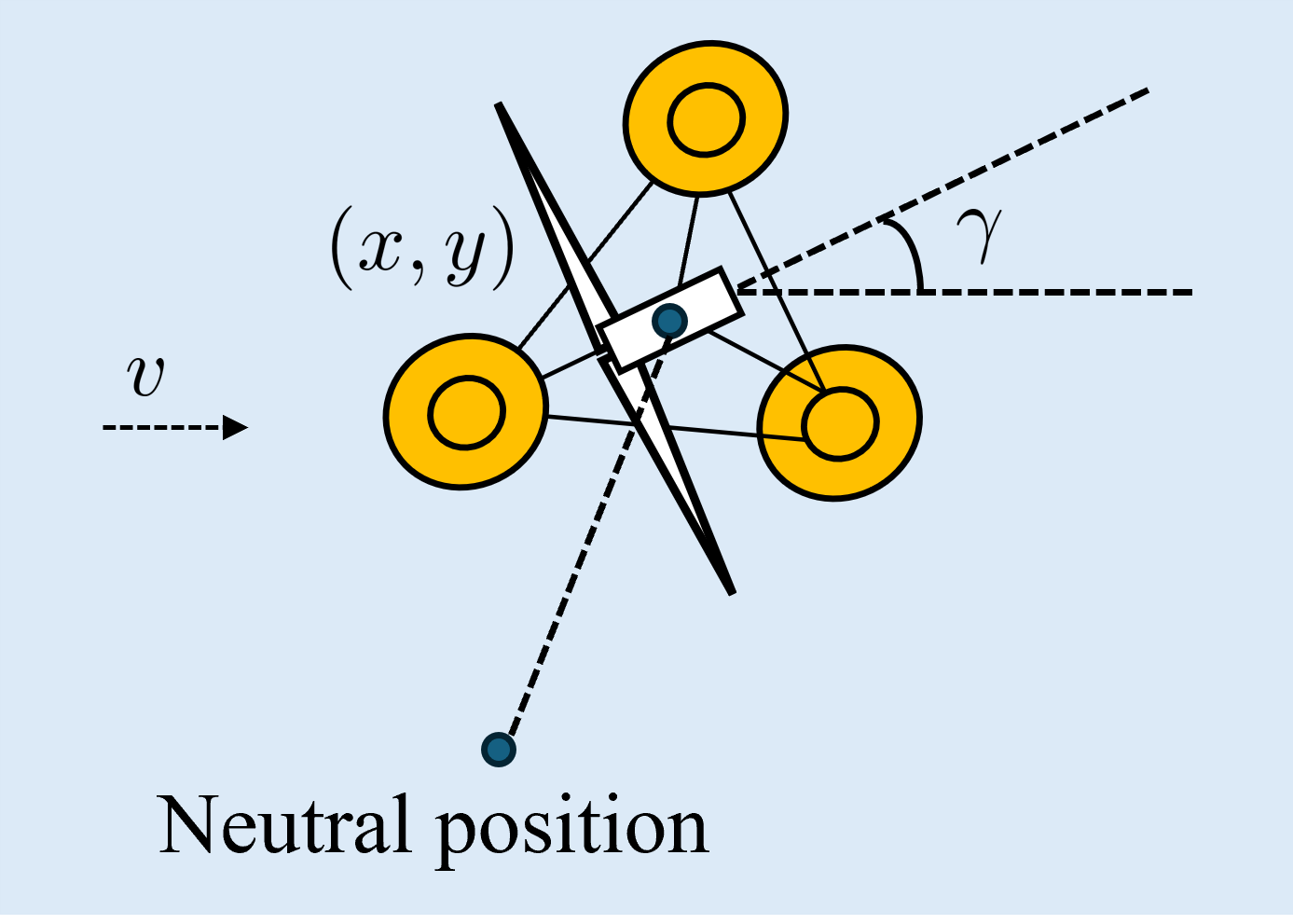}
    \caption{Schematic demonstration of variable definition.}
    \label{fig:var}
\end{figure}

We consider a FOWF consisting of \(N\) wind turbines. Let \(n \in \{1,2,\dots, N\}\) index all FOWTs. At each time step~\(k = 1,2,\dots\), each FOWT has a corresponding position \((x_{n,k},y_{n,k})\)~[m], which represents the distance from its neutral position, and its power output \(p_{n,k}\) [MW], given inflow wind condition $v_k \in \mathbb{R}^{2\times1}$~[m/s] in the $x$ and $y$ directions and a nacelle yaw angle~\(\gamma_{n,k}\)~[deg], where \(\gamma_{n,k}=0^\circ\) represents no nacelle yaw movement from the FOWT corresponding to the global coordinate. Figure~\ref{fig:var} shows the definition of $\gamma$ and $(x,y)$ for an individual FOWT. The variables above are of interest, whereas all remaining variables are denoted by the slack variable \(s_{n,k}\) for notational convenience. Therefore, at each time step $k$, the state variable of each FOWT is defined as:
\begin{equation} \label{eq:ss-define}
\begin{aligned}
        z_{n,k} &= \begin{bmatrix}
        x_{n,k} & y_{n,k} & s_{n,k}
    \end{bmatrix},
\end{aligned}
\end{equation}
the input variable is $\gamma_{n,k}$, and the output variable is $p_{n,k}$.

In a FOWF, by stacking variables of all FOWTs in column vectors, we obtain the state, input, and output variables of the entire FOWF at time step \(k\) as:
\begin{equation} \label{eq:augmentState}
    \begin{aligned}
        Z_k &= \begin{bmatrix} z_{1,k} \\  \vdots \\ z_{N,k} \end{bmatrix} &
        \Gamma_k &= \begin{bmatrix} \gamma_{1,k} \\ \vdots \\ \gamma_{N,k} \end{bmatrix}&
        P_k &= \begin{bmatrix} p_{1,k} \\ \vdots \\ p_{N,k} \end{bmatrix},
    \end{aligned}
\end{equation}
Given the above definitions, the dynamics of a realistic FOWF in discrete time can be described by:
\begin{equation} \label{eq:FOWF-discrete-high}
\begin{aligned}
    Z_{k+1} &= f(Z_k, \Gamma_k, v_k) \\
    P_{k} &= g(Z_k, \Gamma_k, v_k).
\end{aligned}
\end{equation}

Given a fixed nacelle yaw angle vector~$\Gamma$ and wind condition~$v$ while keeping other FOWT control inputs, i.e., blade pitches and generator torque, remain constant, the FOWF settles to a unique equilibrium satisfying $\bar{Z}(\Gamma,v)$ and $\bar{P}(\Gamma,v)$. Therefore, inducing the
steady-state input-to-output map:
\begin{equation} \label{eq:FOWF-discrete-low}
    \bar{P} = h(\Gamma,v) := g\big(\bar{Z}(\Gamma,v),\, \Gamma, v\big).
\end{equation}

Based on the above system descriptions, we introduce the assumptions made in this work in the following section.

\subsection{Assumptions on Wind Farms} \label{sec:assumption}
We first assume the following regarding baseline turbine-level control.

\begin{assumption} \label{assump:baseline}
    Each FOWT uses a baseline controller to regulate its stability and power output performance~\cite{NREL5MW}.
\end{assumption}

Based on Assumption~\ref{assump:baseline}, repositioning FOWTs by changing \(\gamma_{n,k}\) does not induce instability and thus fulfills the ``stabilize-then-optimize'' requirement of online feedback optimization~\cite{belgioioso2024online}. 

Based on Assumption~\ref{assump:baseline}, we assume the following about measurement availability to ensure the practical feasibility of the proposed method.

\begin{assumption} \label{assump:measurements}
    Sensors on each FOWT$_n$ can measure its $z_{n,k}$, $\gamma_{n,k}$, and $p_{n,k}$ at every time step \(k\). Moreover, freestream FOWTs can measure~$v_k$ using existing wind sensors~\cite{WFC_Review}.
\end{assumption}

We define the neighbor set~$\mathcal{N}_n$ of each FOWT$_n$ as the set of indices of FOWTs that are aerodynamically coupled with it and denote the neighboring turbines of FOWT$_n$ by $\{\text{FOWT}_m\}_{m\in\mathcal{N}_n}$. It is important to note that the definition of $\mathcal{N}_n$ is based on physical coupling rather than communication coupling, i.e., FOWTs that interact with each other through wake effects in both upstream and downstream directions. We then make the following assumption about the change in the neighboring set during FOWF operation.

\begin{assumption} \label{assump:neighbor}
    The neighboring set~$\mathcal{N}_n$ is time-invariant and can be obtained based on FOWF layouts.
\end{assumption}

\begin{figure}[h!]
    \centering
    \includegraphics[width=.7\linewidth]{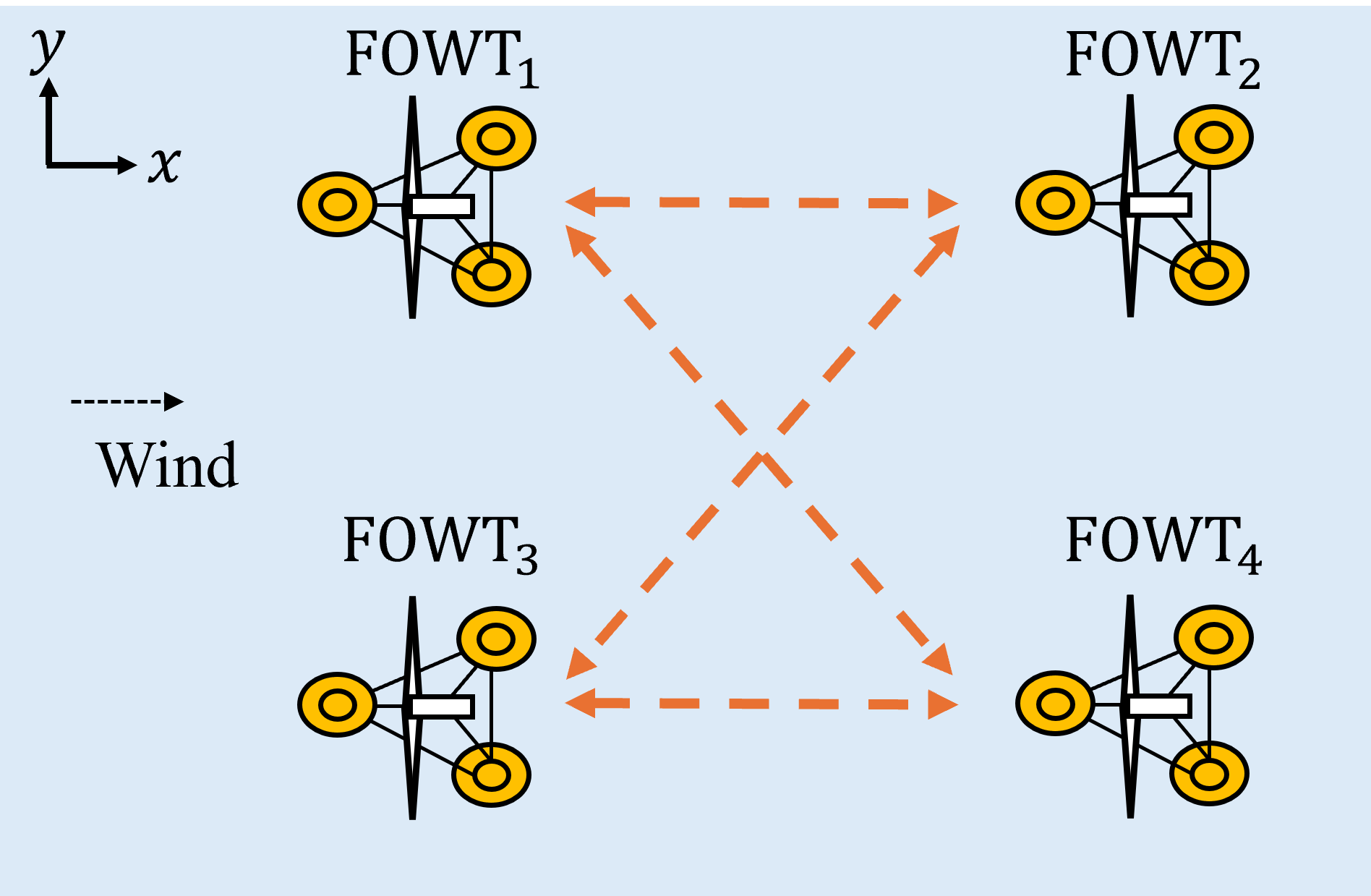}
    \caption{Communication topology of an example FOWF in a 2-by-2 configuration. Orange dashed lines represent communication directions.}
    \label{fig:communication}
\end{figure}

Figure~\ref{fig:communication} illustrates the neighboring set definition and corresponding communication topology of a 2-by-2 FOWF. For FOWT$_1$, FOWT$_3$ is located crosswind and is thus unlikely to be aerodynamically coupled with it, which yields $\mathcal{N}_1 = \{2,4\}$. For the same reasoning, $\mathcal{N}_2 = \{1,3\}$, $\mathcal{N}_3 = \{2,4\}$, and $\mathcal{N}_4 = \{1,3\}$. 

Finally, we make the following assumption regarding communication among neighboring FOWTs.

\begin{assumption} \label{assump:communication}
    FOWT$_n$ can communicate with its neighboring turbines $\{\text{FOWT}_m\}_{m\in\mathcal{N}_n}$ by sending $z_{n,k}$, $\gamma_{n,k}$, and $p_{n,k}$ at each time step $k$.
\end{assumption}

\subsection{Wind Farm Control Problem Formulation}
Based on the above definitions and assumptions, we formulate the control problem in this section.

\subsubsection{Cost Function Definition}
The objective is to maximize the total steady-state power output of the FOWF. Therefore, we define the cost function for each FOWT$_n$ as its power efficiency~\cite{kheirabadi2020real}:
\begin{equation} \label{eq:cost}
    \phi(\bar{p}_n) := 1 - \frac{\bar{p}_n}{P_\text{rate}},
\end{equation}
with $P_\text{rate}$ denotes the rated power and $\bar{p}_n$ derived from Equation~\eqref{eq:FOWF-discrete-low} under input $\Gamma$ and wind condition $v$. Subsequently, the aggregated cost function of the FOWF to be minimized is
\begin{equation} \label{eq:aggregatedcost}
    \Phi(\bar{P}) = \sum_{n=1}^N \phi(\bar{p}_n),
\end{equation}
where $\phi$ is defined in Equation~\eqref{eq:cost}.

\subsubsection{Problem Formulation}
Based on the above definitions and assumptions, the optimization problem of deriving the optimal nacelle yaw angles to maximize aggregated wind farm power output is
\begin{equation}
\begin{aligned}
    \min_{\Gamma} \quad & \Phi(\bar{P}) \\
    \text{s.t.}\quad & \bar{P} = h(\Gamma,v)\\ 
    & \Gamma \in \mathcal{U}^N,
\end{aligned}
\label{eq:optiProb}
\end{equation}
\noindent where $\mathcal{U}$ denotes the feasible nacelle yaw angle set imposed to reduce fatigue induced by excessive yawing~\cite{thedin2025load}.


\subsubsection{Proposed Controller Structure}
\begin{figure}[h!]
    \centering
    \includegraphics[width=0.8\linewidth]{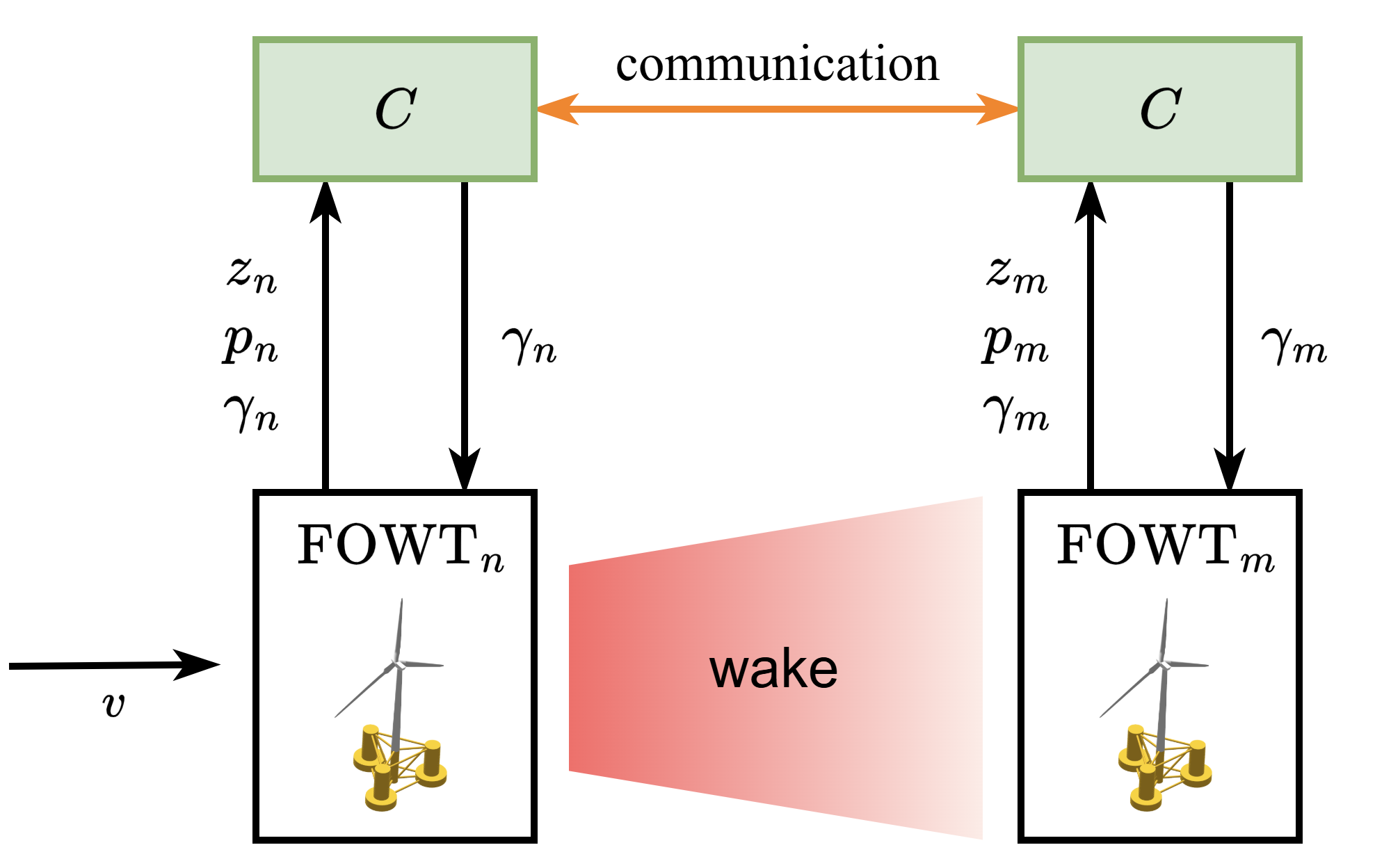}
    \caption{The block diagram shows the control structure.}
    \label{fig:BD}
\end{figure}

Figure~\ref{fig:BD} illustrates the block diagram of the designed control structure to solve Equation~\eqref{eq:optiProb} in a distributed manner. For simplicity, the figure only uses a 1-by-2 FOWF and omits the time index. As the figure reveals, the controller blocks $C$ derive optimal nacelle yaw angles $\gamma_{i,k+1}$ and $\gamma_{j,k+1}$ for FOWT$_i$ and FOWT$_j$, respectively. These controllers communicate with each other by exchanging $z_{n,k}$, $\gamma_{n,k}$, and $p_{n,k}$, thereby illustrating the distributed nature of the control structure.

In the following section, we propose the distributed cooperative online feedback optimization framework to solve Equation~\eqref{eq:optiProb}.

\section{Distributed Cooperative Online Feedback Optimization Framework} \label{sec:method}
In this section, we present the distributed cooperative online feedback optimization framework to solve the proposed cooperative optimization problem. Online feedback optimization is designed to control dynamic physical systems toward optimal steady states with minimal model dependency~\cite{hauswirth2024optimization}. Accordingly, in Section~\ref{sec:gradientFlow}, we analyze the gradient flow of the optimization problem and show that, under online feedback optimization, deriving optimal control actions requires only the cost-function gradient and the steady-state input–output sensitivity. Furthermore, because the global cost of the wind farm is expressed as the sum of individual costs, we show in Section~\ref{sec:gradient} that the gradient can be estimated in a distributed manner from real-time measurements. Finally, in Section~\ref{sec:algorithm}, we present the proposed algorithm.

\subsection{Gradient Flow Analysis} \label{sec:gradientFlow}
In this section, we analyze the gradient of the FOWF problem in Equation~\eqref{eq:optiProb}. By incorporating the equality constraint of the steady-state mapping into the cost function, the problem can be simplified to:
\begin{equation}
\begin{aligned}
    \min_{\Gamma} \quad & \Phi(h(\Gamma, v)) \\
    \text{s.t.}\quad 
    & \Gamma \in \mathcal{U}^N.
\end{aligned}
\label{eq:optiProb2}
\end{equation}
Subsequently, Equation~\eqref{eq:optiProb2} can be solved by using projected gradient descent~\cite{boyd2004convex}, and the nacelle yaw angle for FOWT$_n$ is updated as
\begin{equation} \label{eq:linesearch}
    \gamma_{n} \leftarrow \mathcal{P}_{\mathcal{U}}\big(\gamma_{n} - \alpha\, \frac{\partial \Phi\big(h(\Gamma, v)\big)}{\partial \gamma_{n}}\big) \Big|_{\gamma_n=\gamma_{n,k}},
\end{equation}
where $\alpha$ is the step size and $\mathcal{P}_{\mathcal{U}}$ denotes the Euclidean projection onto $\mathcal{U}$. The search direction is given by the partial derivative obtained by
\begin{equation} \label{eq:gradientAnalysis1.2}
    \frac{\partial \Phi\big(h(\Gamma, v)\big)}{\partial \gamma_{n}} \Big|_{\gamma_n=\gamma_{n,k}}
    = -\frac{1}{P_\text{rate}}\sum_{i=1}^{N}\frac{\partial\bar{p}_i}{\partial \gamma_{n}}\Big|_{\gamma_n=\gamma_{n,k}},
\end{equation}
where Equation~\eqref{eq:gradientAnalysis1.2} can be derived by using the chain rule,
\begin{equation} \label{eq:gradientAnalysis1}
    \frac{\partial \Phi\big(h(\Gamma, v)\big)}{\partial \gamma_{n,k}}\Big|_{\gamma_n=\gamma_{n,k}}
    = \sum_{i=1}^{N} \frac{\partial \Phi}{\partial \bar{p}_i}\,
      \frac{\partial \bar{p}_i}{\partial \gamma_{n}}\Big|_{\gamma_n=\gamma_{n,k}},
\end{equation}
and the definition of the cost function in Equation~\eqref{eq:cost}. As Equation~\eqref{eq:gradientAnalysis1} reveals, the search direction can be obtained without explicit knowledge of the system dynamics in Equations~\eqref{eq:FOWF-discrete-high} and~\eqref{eq:FOWF-discrete-low}, thereby illustrating the advantage of the online feedback optimization method. 

Subsequently, the search direction can be estimated in a distributed manner. Because \(\mathcal{N}_n\) contains only the FOWTs aerodynamically coupled with \(\mathrm{FOWT}_n\), \(\partial \bar{p}_p/\partial \gamma_{n,k} = 0\) for all \(p \notin \mathcal{N}_n\). As a result, Equation~\eqref{eq:gradientAnalysis1.2} can be further reduced to 
\begin{equation} \label{eq:gradientAnalysis2}
    \frac{\partial \Phi\big(h(\Gamma, v)\big)}{\partial \gamma_{n}}
    = -\frac{1}{P_\text{rate}} \Big[\frac{\partial \bar{p}_n}{\partial \gamma_{n}} + \sum_{m\in\mathcal{N}_n} \frac{\partial \bar{p}_m}{\partial \gamma_{n}}\Big],
\end{equation}
where the first term represents the sensitivity of FOWT$_n$'s own performance to $\gamma_{n,k}$, and the second term represents the sensitivity of the performance of $\{\text{FOWT}_m\}_{m\in\mathcal{N}_n}$ to $\gamma_{n,k}$. Thus, Equation~\eqref{eq:gradientAnalysis2} provides the gradient information necessary to solve Equation~\eqref{eq:optiProb2} and can be obtained in a fully distributed manner.

In the following section, we introduce the bandit feedback methods to estimate the two sensitivity terms in Equation~\eqref{eq:gradientAnalysis2} to obtain the search direction.

\subsection{Bandit Feedback Gradient Estimation} \label{sec:gradient}
\begin{figure}[h!]
    \centering
    \includegraphics[width=.9\linewidth]{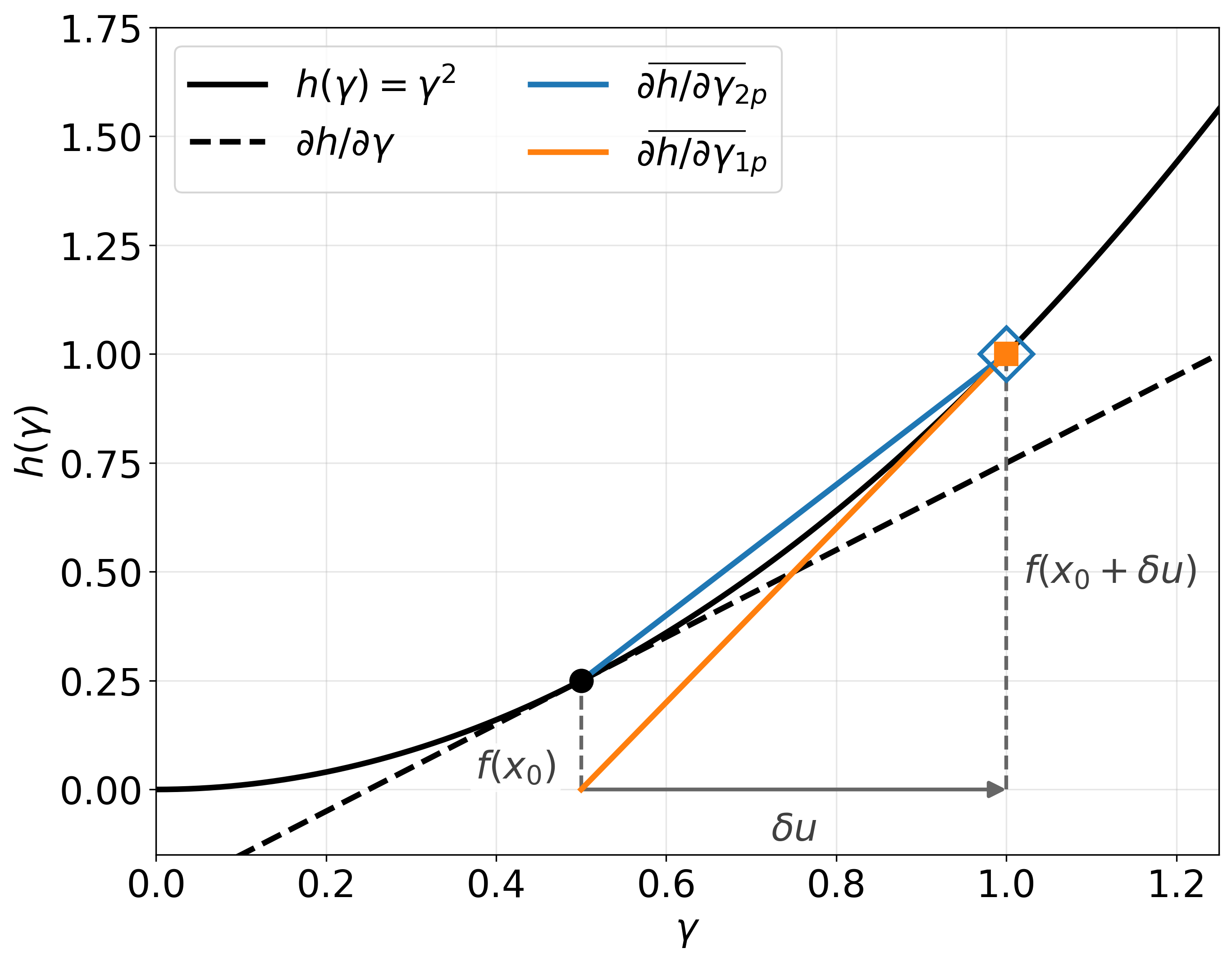}
    \caption{Example of one-point ($1p$) and two-point ($2p$) bandit gradient estimators applied to function $h(\gamma)=\gamma^2$ at point $\gamma=0.5$. Black dashed, orange, and blue lines represent the true derivative~$\partial h /\partial\gamma$ and the estimated derivative $\overline{\partial h /\partial\gamma}$ using $1p$ and $2p$, respectively.}
    \label{fig:bandit}
\end{figure}

To estimate the two sensitivity terms in Equation~\eqref{eq:gradientAnalysis2}, we use a bandit feedback gradient estimator~\cite{yi2022regret}. In the literature, this approach is also referred to as feedback-based optimization~\cite{hauswirth2024optimization}. The key idea is to construct stochastic gradient estimates by evaluating the steady-state output after perturbing the system input. In this work, we adopt the one-point bandit estimator~\cite{flaxman2004online} for its simplicity and computational speed, and we also adopt the two-point bandit estimator as an alternative because it offers lower variance~\cite{li2023survey}. Figure~\ref{fig:bandit} illustrates the example of applying the one-point ($1p$) and
two-point ($2p$) bandit estimators to function $h(\gamma)=\gamma^2$ at $\gamma=0.5$ with identical probing direction and magnitude. The derivative estimate $\overline{\partial h/\partial\gamma}$ is obtained from analyzing changes in the system outputs in response to perturbed inputs: $1p$ uses only the output from the perturbed point, whereas $2p$ uses outputs of both the original point and the perturbed point.

We first introduce the two-point bandit estimator, since it follows most directly from the first-order Taylor expansion of the steady-state output mapping~$h$.

\subsubsection{Two-point estimator} We define the perturbed input of FOWT$_n$ as:
\begin{equation} \label{eq:perturbInput}
    \tilde{\gamma}_{n,k} := \gamma_{n,k} + \delta u_{n,k},
\end{equation}
\noindent where $\delta > 0$ denotes the exploration amplitude and $u_{n,k}$ as the random exploration direction. To ensure unbiased gradient estimation, $u_{n,k}$ is chosen so that $\mathbb{E}[u_{n,k}]=0$ and $\mathbb{E}[u_{n,k}^2]=\frac{1}{d_n}$ where $d_n$ denotes the dimension of~$\gamma_n$. For notation convenience, we define $\Gamma_k^{(n)}\in\mathbb{R}^{N\times1}$ as the input vector with only the $n$-th entry replaced by $\tilde{\gamma}_{n,k}$. The two-point estimator is then obtained by perturbing the current input~$\Gamma_k$ and comparing the output at the perturbed and unperturbed points:
\begin{equation} \label{eq:two-bandit}
\begin{aligned}
    \widehat{\frac{\partial\bar{p}_n}{\partial \gamma_n}} := \frac{d_n u_{n,k}}{\delta}
    \Big( [h(\Gamma_k^{(n)}, v_k)]_n - [h(\Gamma_k, v_k)]_n \Big).
\end{aligned}
\end{equation}

\subsubsection{One-point estimator} Estimating the gradient from Equation~\eqref{eq:two-bandit} requires two evaluations of~$h$, leading to computational time that might not be suitable for real-time optimization~\cite{hauswirth2024optimization}. Therefore, we introduce the alternative one-point bandit feedback estimator. 

Taking the expectation of Equation~\eqref{eq:two-bandit} leads to
\begin{equation} \label{eq:one-bandit-transition}
\begin{aligned}
        &\mathbb{E}\Big[\frac{d_n u_{n,k}}{\delta}\big([h(\Gamma_k^{(n)}, v_k)]_n - [h(\Gamma_k, v_k)]_n\big)\Big] \\
        &\quad= \mathbb{E}\Big[\frac{d_n u_{n,k}}{\delta}[h(\Gamma_k^{(n)}, v_k)]_n\Big] - \mathbb{E}\Big[\frac{d_n u_{n,k}}{\delta}[h(\Gamma_k, v_k)]_n\Big]\\
        &\quad= \mathbb{E}\Big[\frac{d_n u_{n,k}}{\delta}[h(\Gamma_k^{(n)}, v_k)]_n\Big],
\end{aligned}
\end{equation}
since $\mathbb{E}[u_{n,k}]=0$. Thus, the one-point bandit can be obtained as:
\begin{equation} \label{eq:one-bandit}
\begin{aligned}
    \widehat{\frac{\partial\bar{p}_n}{\partial \gamma_n}} := \frac{d_n u_{n,k}}{\delta}\,
    [h(\Gamma_k^{(n)}, v_k)]_n.
\end{aligned}
\end{equation}
Different from Equation~\eqref{eq:two-bandit}, Equation~\eqref{eq:one-bandit} only requires one evaluation of $h$ to acquire the estimated gradient. 

Applying the estimator to the output of FOWT$_n$ yields the own sensitivity estimate $\widehat{\partial\bar{p}_n/\partial \gamma_n}$, while applying it to the output of FOWT$_m$ yields the cross sensitivity estimate $\widehat{\partial\bar{p}_m/\partial \gamma_n}$ for each $m\in\mathcal{N}_n$. Thus, both sensitivity terms in Equation~\eqref{eq:gradientAnalysis2} can be acquired. Building on this knowledge, we propose the distributed cooperative online feedback optimization algorithm in the following section.

\subsection{Distributed Cooperative Online Feedback Optimization Algorithm} \label{sec:algorithm}
The main principle of the designed algorithm is to use the steady-state mapping to estimate the two sensitivity terms in Equation~\eqref{eq:gradientAnalysis2} and derive the optimal nacelle yaw angle using Equation~\eqref{eq:linesearch}. 

Algorithm~\ref{alg:doo} summarizes the proposed algorithm, in which each FOWT$_n$ updates its nacelle action using its own measurements and communication with its neighbors $\{\text{FOWT}_m\}_{m\in\mathcal{N}_n}$. Specifically, after selecting $\tilde{\gamma}_{n,k}$, FOWT$_n$ sends it to its neighbors $\{\text{FOWT}_m\}_{m\in\mathcal{N}_n}$. Both FOWT$_n$ and these neighbors then compute their steady-state outputs in response to $\Gamma_k^{(n)}$ using Equation~\eqref{eq:FOWF-discrete-low}. The neighbors return their output responses
to FOWT$_n$, which uses the received responses to compute
$\widehat{\partial\bar{p}_n/\partial \gamma_n}$ and $\widehat{\partial\bar{p}_m/\partial \gamma_n}$ at $\gamma_n=\gamma_{n,k}$ using methods introduce in Section~\ref{sec:gradient}, and to assemble the estimated gradient $\left.\widehat{\partial\Phi/\partial \gamma_n}\right|_{\gamma_n=\gamma_{n,k}}$ according to
Equation~\eqref{eq:gradientAnalysis2}. Finally, $\gamma_{n,k}$ is updated accordingly, and the process repeats.

\begin{algorithm}[h!]
\caption{Distributed Cooperative Online Feedback Optimization.}
\label{alg:doo}
\begin{algorithmic}
    \STATE \textbf{Input:} stepsize $\{\alpha\}$, exploration $\{\delta\}$.
    \STATE \textbf{Initialize:} $\gamma_{n,1} \in \mathcal{U} \quad \forall n \in \{1, \dots, N\}$.
    \FOR{$k = 1, 2, \dots$}
        \FOR{$n = 1, \dots, N$ sequentially}
            \STATE 1. FOWT$_n$ draws $u_{n,k} \in \{-1,+1\}$ uniformly and select $\tilde{\gamma}_{n,k}$ according to Equation~\eqref{eq:perturbInput}.
            \STATE 2. FOWT$_n$ sends $\tilde{\gamma}_{n,k}$ to $\{\text{FOWT}_m\}_{m\in\mathcal{N}_n}$.
            \STATE 3. Both FOWT$_n$ and $\{\text{FOWT}_m\}_{m\in\mathcal{N}_n}$ compute output $[h(\Gamma_k^{(n)}, v_k)]_{n\cup\{m\}}$ in response to~$\Gamma_k^{(n)}$ using Equation~\eqref{eq:FOWF-discrete-low}.
            \STATE 4. $\{\text{FOWT}_m\}_{m\in\mathcal{N}_n}$ send $[h(\Gamma_k^{(n)}, v_k)]_{\{m\}}$ back to FOWT$_n$.
        \ENDFOR
        \FOR{$n = 1, \dots, N$ in parallel}
            \STATE 1. Using $[h(\Gamma_k^{(n)},v_k)]_{n\cup\{m\}}$ and $\Gamma_k^{(n)}$, estimate
            \begin{equation*}
                \left.\widehat{\frac{\partial\bar{p}_n}{\partial \gamma_n}}\right|_{\gamma_n=\gamma_{n,k}}
                \quad\text{and}\quad
                \left.\widehat{\frac{\partial\bar{p}_m}{\partial \gamma_n}}\right|_{\gamma_n=\gamma_{n,k}}
            \end{equation*}
            via Equation~\eqref{eq:two-bandit} or~\eqref{eq:one-bandit}.
            \STATE 2. Assemble $\left.\widehat{\partial\Phi/\partial \gamma_n}\right|_{\gamma_n=\gamma_{n,k}}$ based on Equation~\eqref{eq:gradientAnalysis2}.
            \STATE 3. Update:
            \begin{equation*}
                \gamma_{n} \leftarrow \mathcal{P}_{\mathcal{U}}\big(\gamma_{n} - \alpha\widehat{\frac{\partial\Phi}{\partial \gamma_n}}\big)\Big|_{\gamma_n=\gamma_{n,k}};
            \end{equation*}
        \ENDFOR
    \ENDFOR
    \STATE \textbf{Output:} $\{\Gamma_{k+1}\}$.
\end{algorithmic}
\end{algorithm}

\begin{figure}[h!]
    \centering
    \includegraphics[width=\linewidth]{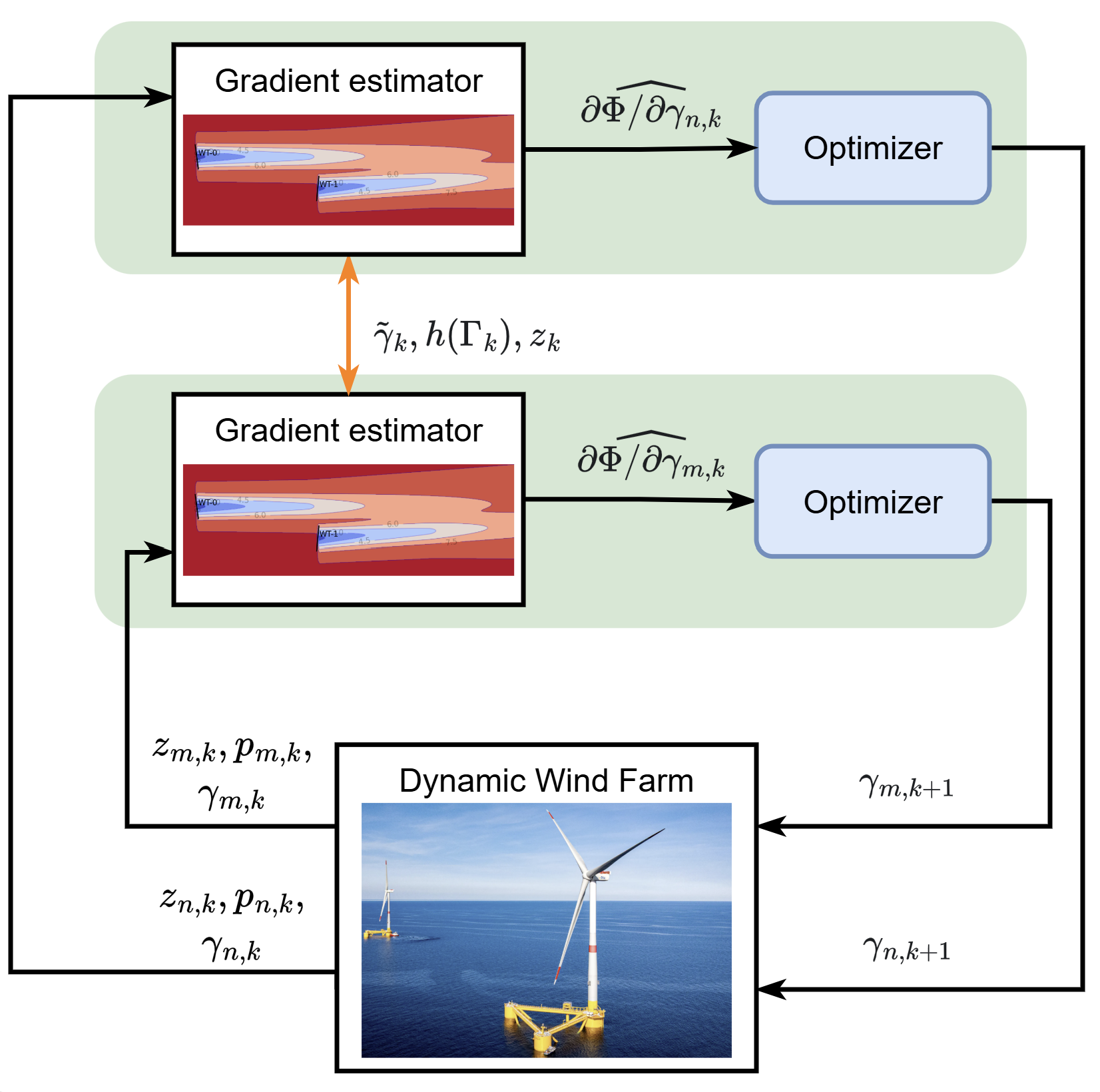}
    \caption{Detail of the control block~$C$. The FOWF shows the WindFloat Atlantic project in Portugal. Image courtesy of LEFGL / Ocean Winds.}
    \label{fig:BD_DOFO}
\end{figure}

Consequently, Figure~\ref{fig:BD_DOFO} presents the details of the designed control system. For consistency, its structure follows that of Figure~\ref{fig:BD}. For notational convenience, the turbine index is omitted from variables passed between FOWTs. As shown in the figure, each controller contains a gradient estimator, which uses the methods introduced in Section~\ref{sec:gradient} to estimate $\widehat{\partial\Phi/\partial \gamma_n}$ for FOWT$_n$. Subsequently, the optimizer employs the algorithm introduced in Section~\ref{sec:algorithm} to obtain the optimal nacelle yaw angle for time step $k+1$.

\section{Simulation Results} \label{sec:simulation}
In this section, we validate the effectiveness of the designed method in numerical simulations.

\subsection{Simulation Setup}
In this work, we use wind farm models of different fidelities to represent Equations~\eqref{eq:FOWF-discrete-high} and~\eqref{eq:FOWF-discrete-low} respectively. Based on the extent of wake features they capture, wind farm models are categorized into different fidelities~\cite{boersma2017tutorial}. The mid-fidelity simulator FAST.Farm~\cite{FastFarm} is used to represent Equation~\eqref{eq:FOWF-discrete-high}. This simulator solves the thin shear-layer approximation of the Reynolds-Averaged Navier-Stokes equations to simulate the wind farm wake dynamics~\cite{FastFarm, kheirabadi2019quantitative}. On the other hand, the low-fidelity steady-state wind farm simulator FOWFSim~\cite{FOWFSim} is used to represent Equation~\eqref{eq:FOWF-discrete-low}, which satisfies the requirement of a well-defined steady-state mapping~\cite{hauswirth2024optimization}. 

The National Renewable Energy Laboratory (NREL) 5~MW semi-submersible FOWT~\cite{NREL5MW, NREL5MW_FOWT} is selected as the objective turbine, meaning that the rotor diameter~\(D = 126\)~[m] and \(P_\text{rate}=5\)~[MW]. Furthermore, all simulations were run using a self-developed interface for wind farm control integration~\cite{ffconnect} on a laptop equipped with a 24-core Intel Core Ultra CPU and 32 GB of RAM. The sampling frequency is set to $0.2$~Hz as a balance of speed and stability.

The mooring lines of each NREL 5~MW semisubmersible FOWT are extended to 970 m to allow turbine repositioning control~\cite{kheirabadi2019modeling}. The feasible input set is set to $\mathcal{U}=[-30, 30]$~[deg] following industry practice~\cite{zong2021experimental}.

The hyperparameters for Algorithm~\ref{alg:doo} are summarized in Table~\ref{tab:hyperparams}. Since the one-point bandit estimator produces a much larger and noisier gradient estimate, its step size is set much smaller to damp the resulting variance and oscillations. The two step sizes are chosen so that both estimators yield yaw updates of comparable magnitude, keeping the comparison fair.

\begin{table}[h!]
    \centering
    \caption{Hyperparameters of the proposed algorithm.}
    \label{tab:hyperparams}
    \begin{tabular}{clc}
        \hline
        Symbol & Description & Value \\
        \hline
        $\alpha^{\text{1p}}$ & one-point bandit step & $10$ \\
        $\alpha^{\text{2p}}$ & two-point bandit step & $500$ \\
        $\delta$        & Exploration radius & $2^\circ$ \\
        \hline
    \end{tabular}
\end{table}

\begin{figure}[htbp]
    \centering
    \begin{subfigure}[b]{\linewidth}
        \centering
        \includegraphics[width=\linewidth]{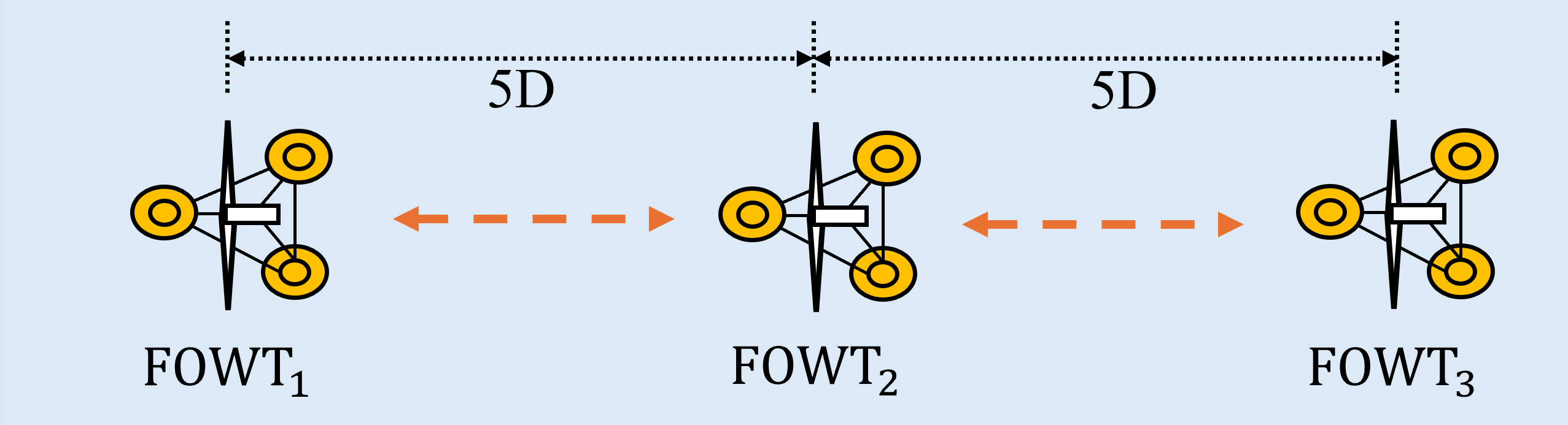}
        \caption{Array wind farm configuration.}
        \label{fig:FOWF1}
    \end{subfigure}
    \\[1ex]
    \begin{subfigure}[b]{0.7\linewidth}
        \centering
        \includegraphics[width=\linewidth]{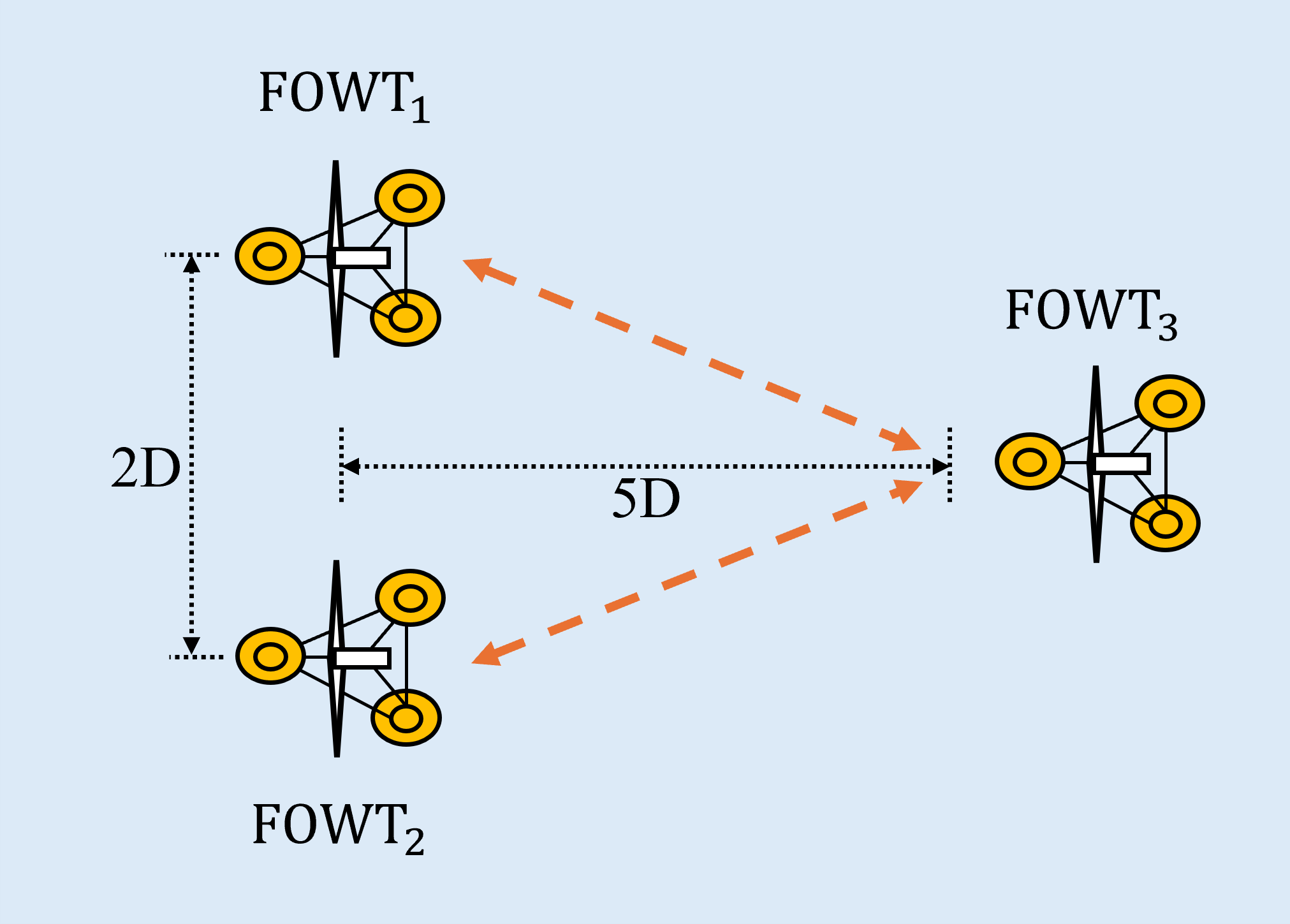}
        \caption{Non-array wind farm configuration.}
        \label{fig:FOWF2}
    \end{subfigure}
    \caption{Configurations of tested FOWFs. The orange arrows indicate communication between FOWTs.}
    \label{fig:FOWF}
\end{figure}

To thoroughly evaluate the proposed method, we test it on two FOWF configurations commonly found in realistic wind farms. Figure~\ref{fig:FOWF1} shows a bird's-eye view of the first configuration, in which three FOWTs are aligned in an array with a spacing of $5D$ between adjacent turbines. The second configuration, shown in Figure~\ref{fig:FOWF2}, is a non-array layout: FOWT$_2$ is offset crosswind from FOWT$_1$ by $2D$, while FOWT$_3$ is placed midway between FOWT$_1$ and FOWT$_2$ in the crosswind direction and $5D$ downstream in the streamwise direction.

\begin{figure}[h!]
    \centering
    \includegraphics[width=\linewidth]{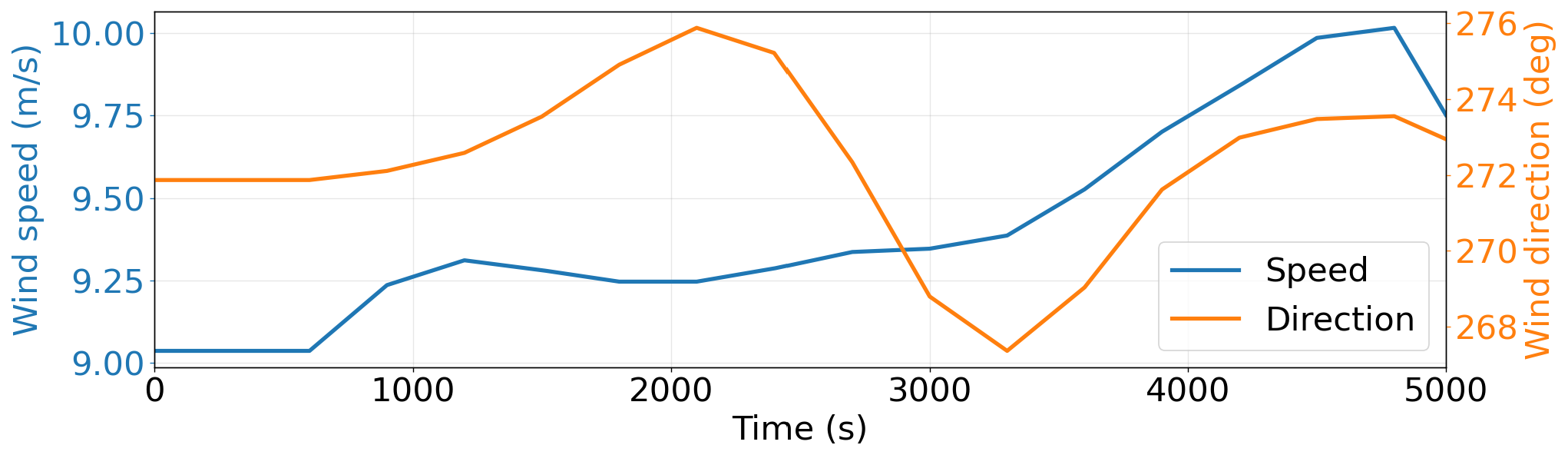}
    \caption{Simulated time-varying wind data.}
    \label{fig:wind}
\end{figure}

For each wind farm configuration, we evaluated the proposed approach under both steady and time-varying wind conditions. In the steady wind case, the wind speed at hub height was maintained at 10~m/s, and the simulation duration was 1000~seconds. In the time-varying case, we used wind measurements from the Wind Resource Database of NREL, specifically a 5000~second measurement from the Pacific West region at a height of 100~m~\cite{WRDBdata}. Figure~\ref{fig:wind} shows the simulated wind conditions, in which both wind direction and wind speed vary over time. As a result, four cases in total are studied in this work, which are summarized in Table~\ref{tab:fourcases}.

Within each of the four cases, we compare three control strategies: a greedy baseline, where no wind farm control logic is involved and each FOWT is controlled solely by the baseline controller with its nacelle yaw angle fixed to $270^\circ$, and two variants of the proposed method using the one-point~($1p$) and two-point~($2p$) bandit feedback gradient estimators. For notational convenience, we refer to the former as the ``greedy" setting and the latter as the ``controlled" setting.

\begin{table}[h!]
    \centering
    \caption{Summary of the four simulation cases.}
    \label{tab:fourcases}
    \begin{tabular}{lcc}
        \hline
         & FOWF configuration & Simulated wind condition \\
        \hline
        Case I & Array & Steady \\
        Case II & Non-array & Steady \\
        Case III & Array & Time-varying \\
        Case IV & Non-array & Time-varying \\
        \hline
    \end{tabular}
\end{table}

\subsection{Performance Metrics}
To evaluate the proposed method comprehensively, we consider several performance metrics that capture both its effectiveness and its computational efficiency.

\subsubsection{Aggregate Wind Farm Power Output}
Because the control objective is to maximize FOWF power production, we first compare the aggregate power production of the FOWFs. As wind farm power does not necessarily reach a static value, we evaluate the percentage increase in cumulative power production over the entire simulation horizon relative to the greedy case. Let
\begin{equation}
    E^{\mathrm{opt}} \coloneqq \sum_{n=1}^{N}\sum_{k=1}^{T} p^{\mathrm{opt}}_{n,k},
    \qquad
    E^{\mathrm{greedy}} \coloneqq \sum_{n=1}^{N}\sum_{k=1}^{T} p^{\mathrm{greedy}}_{n,k}.
\end{equation}
The percentage increase is then defined as
\begin{equation}
    \Delta P = \left( \frac{E^{\mathrm{opt}}}{E^{\mathrm{greedy}}} - 1 \right) \times 100\%.
\end{equation}

\subsubsection{Aggregate Wind Farm Cost}
Second, we compare the aggregate cost defined in Equation~\eqref{eq:aggregatedcost}.

\subsubsection{Restricted Dynamic Regret}
To assess the performance of the proposed online optimization algorithm under non-stationary wind conditions, we adopt dynamic regret, denoted by \(D\text{-}Reg\), as the performance metric~\cite{li2023survey}. In the context of this control problem, dynamic regret is defined as
\begin{equation} \label{eq:DReg}
    D\text{-}Reg \coloneqq \sum_{k=1}^{T} \Big(\Phi(\Gamma_k)- \Phi(\Gamma^*_k)\Big),
\end{equation}
where $\Gamma^*_k$ is the vector of optimal nacelle yaw angles for all FOWTs in the wind farm:
\begin{equation} \label{eq:surrogateOptimalInput}
    \Gamma^*_k := \operatorname*{arg\,min}_{\Gamma\in\mathcal{U}^N} \Phi_k(\Gamma).
\end{equation}

To obtain $\Gamma^*_k$, we use the Nelder-Mead method with multistart~\cite{nelder1965simplex} to solve the optimization problem described in Equation~\eqref{eq:optiProb2} at every time step~$k$. A distributed online optimization algorithm is typically considered to perform well if $D\text{-}Reg$ is bounded by a sublinear term in time $T$.

\subsubsection{Average Computation Time}
To demonstrate the efficiency of the controller, we compare the average computation time per control step required to determine the optimal nacelle yaw angles, denoted by $t_\text{compute}$.

\subsubsection{Average Gradient Variance}
Finally, to compare the different gradient estimators, we assess the average gradient variance as a measure of gradient estimation quality. For each FOWT, we compute the temporal variance of its gradient estimate over the simulation horizon and then average these variances across the wind farm:
\begin{equation} \label{eq:varianceGradient}
    \operatorname{Var}\!\left(\widehat{\frac{\partial\Phi}{\partial \gamma_n}}\right)
    := \frac{1}{N}\sum_{n=1}^{N}\frac{1}{T}\sum_{k=1}^{T}
    \Big(\widehat{\frac{\partial\Phi}{\partial \gamma_{n,k}}}
    - \frac{1}{T}\sum_{k'=1}^{T}\widehat{\frac{\partial\Phi}{\partial \gamma_{n,k'}}}\Big)^{\!2}.
\end{equation}

After defining the above metrics, we then assess the performance of the proposed method, starting from the steady wind cases and then to the time-varying cases.

\begin{figure*}[t]
    \centering
    \begin{subfigure}[b]{0.45\textwidth}
        \centering
        \includegraphics[width=\linewidth]{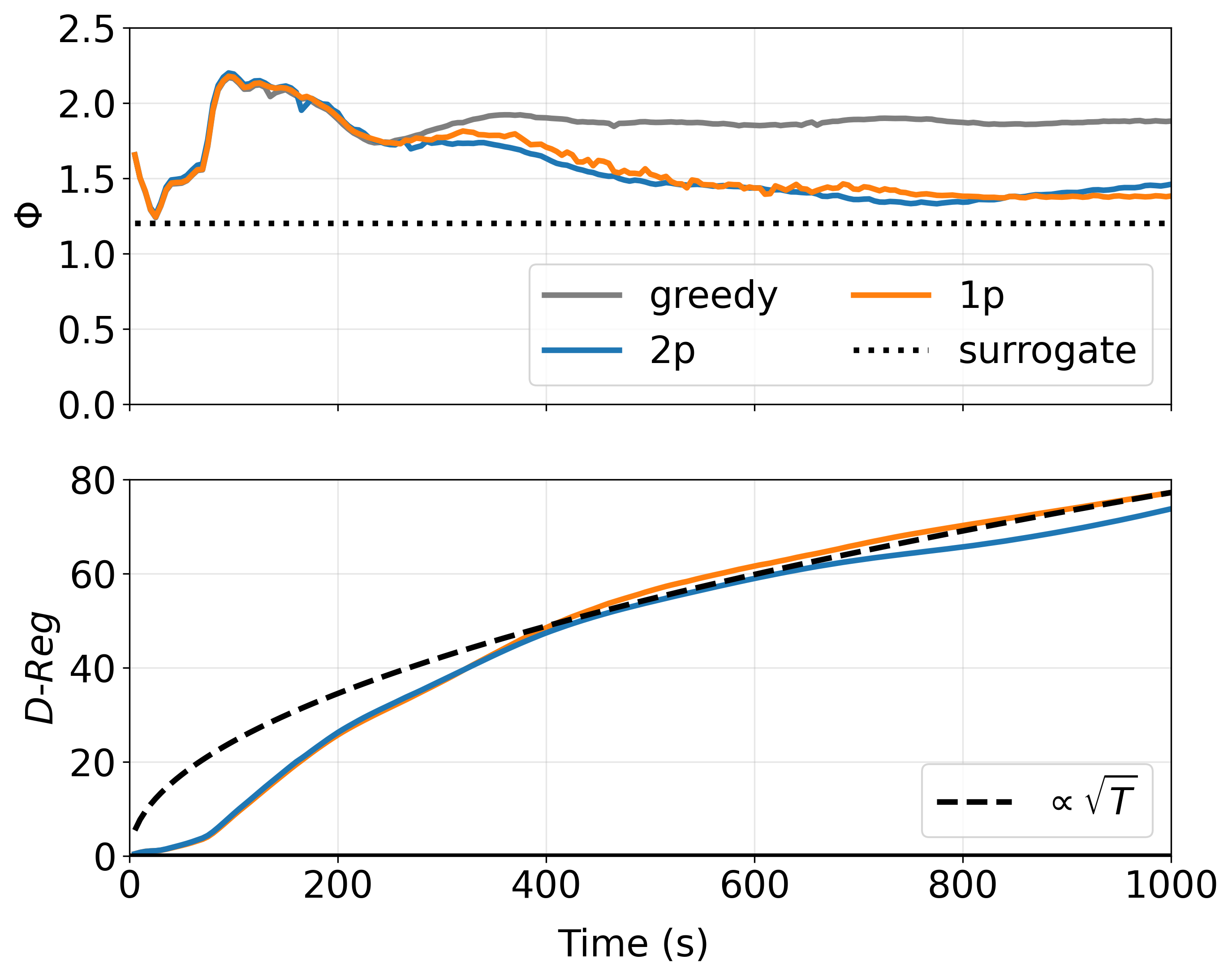}
        \caption{Case I.}
        \label{fig:case1}
    \end{subfigure}%
    \hfill
    \begin{subfigure}[b]{0.45\textwidth}
        \centering
        \includegraphics[width=\linewidth]{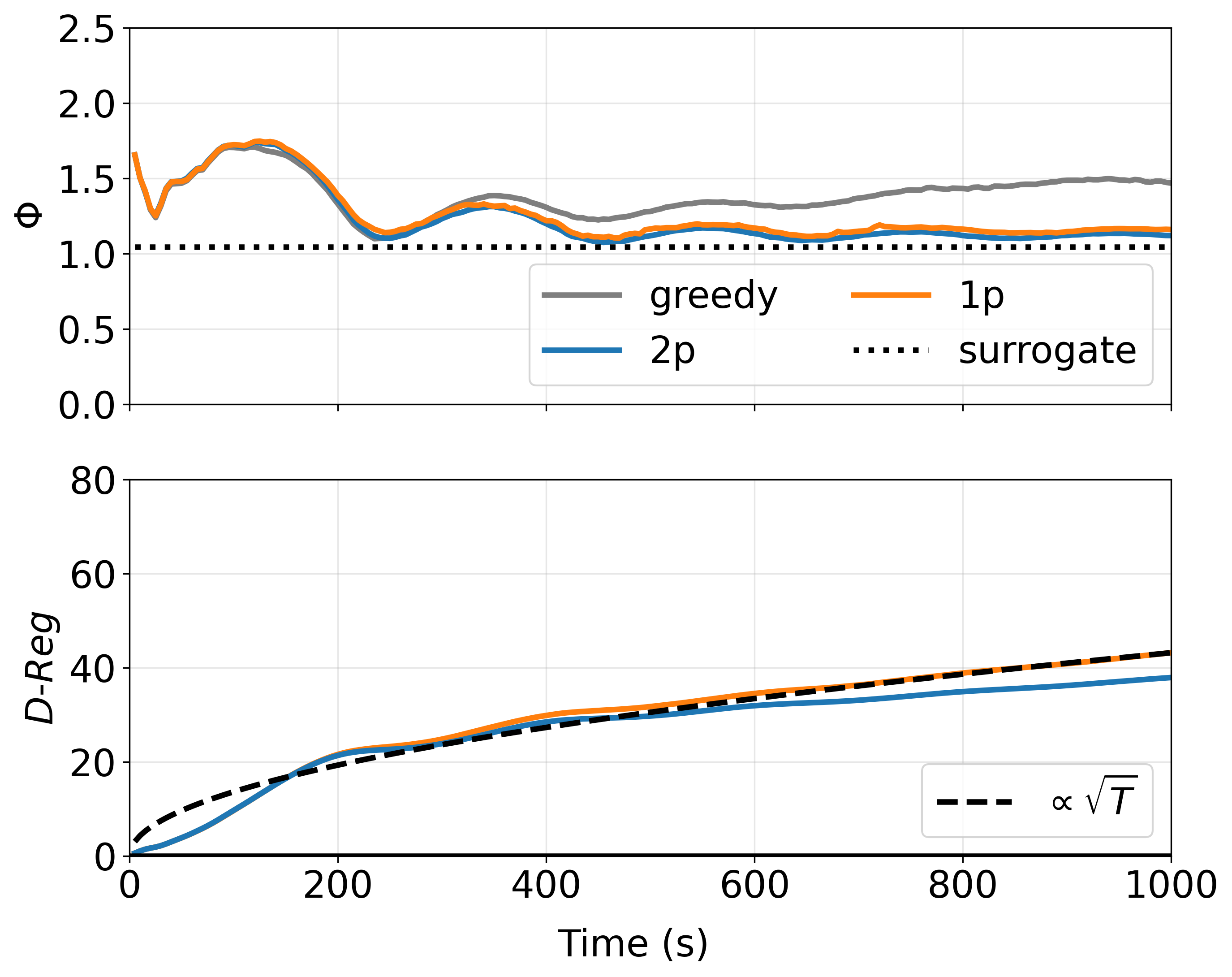}
        \caption{Case II.}
        \label{fig:case2}
    \end{subfigure}

    \vspace{1ex}
    \begin{subfigure}[b]{0.45\textwidth}
        \centering
        \includegraphics[width=\linewidth]{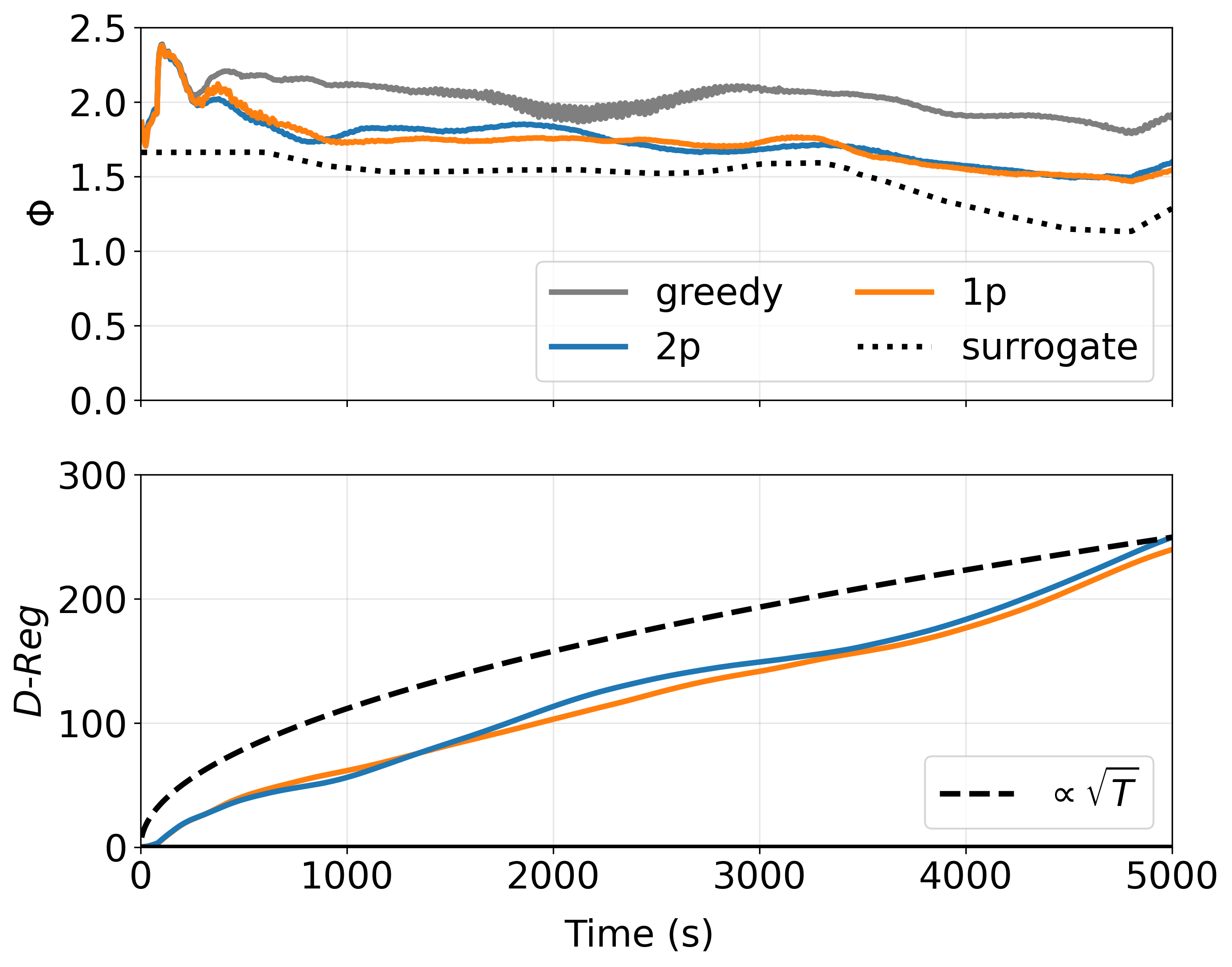}
        \caption{Case III.}
        \label{fig:case3}
    \end{subfigure}%
    \hfill
    \begin{subfigure}[b]{0.45\textwidth}
        \centering
        \includegraphics[width=\linewidth]{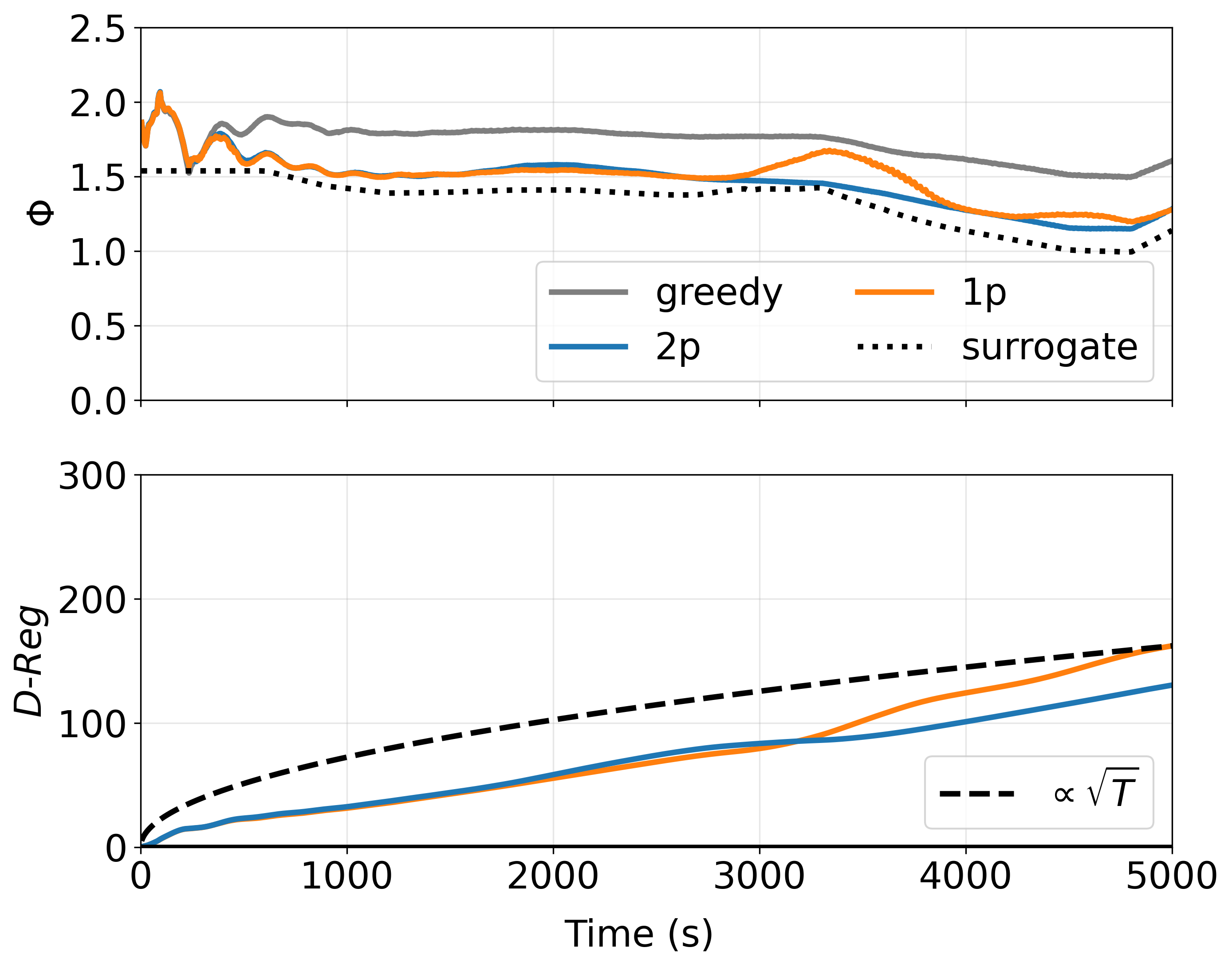}
        \caption{Case IV.}
        \label{fig:case4}
    \end{subfigure}
    \caption{Aggregated wind farm cost~$\Phi$ and restricted dynamic regret~$D\text{-}Reg$ for the four cases summarized in Table~\ref{tab:fourcases}. Here, $1p$ and $2p$ denote the one-point and two-point bandit estimators, respectively, and ``surrogate'' refers to settings in which the FOWF is controlled by~$\Gamma^*_k$.}
    \label{fig:cases_results}
\end{figure*}

\subsection{Summary of Results}
Figure~\ref{fig:cases_results} shows the evolution of the aggregate wind farm cost $\Phi$ and the restricted dynamic regret $D\text{-}Reg$ over time for all four cases summarized in Table~\ref{tab:fourcases}. Results in Figure~\ref{fig:cases_results} reveal that the controlled setting yields a lower $\Phi$ than the greedy setting for all cases, while the surrogate setting achieves the lowest value because it is computed purely in a static environment. Moreover, $D\text{-}Reg$ is bounded by a sublinear term in $T$, which validates the performance of the proposed distributed cooperative online feedback optimization method. In terms of comparison between the two gradient estimators, $1p$ and $2p$ show similar effectiveness in lowering $\Phi$, while $D\text{-}Reg$ for settings using $2p$ is more strictly bounded by the sublinear term of~$\sqrt{T}$. 

\begin{table}[h!]
    \centering
    \begin{tabular}{c c c c c}
    \hline 
    & Estimator & $\Delta P\,[\%]$ & $\operatorname{Var}\!\big(\widehat{\partial\Phi/\partial \gamma_n}\big)$ & $t_\text{compute}\,[\text{s}]$ \\ \hline
    \multirow{2}{*}{Case I}   & $1p$ & 23.65 & 8.05e-2 & 1.45 \\
                              & $2p$ & 25.17 & 2.27e-5 & 1.48 \\ \hline
    \multirow{2}{*}{Case II}  & $1p$ & 8.07  & 1.09e-1 & 1.31 \\
                              & $2p$ & 9.71  & 3.74e-6 & 1.43 \\ \hline
    \multirow{2}{*}{Case III} & $1p$ & 29.25 & 5.94e-2 & 1.42 \\
                              & $2p$ & 30.26 & 6.64e-6 & 1.88 \\ \hline
    \multirow{2}{*}{Case IV}  & $1p$ & 18.51 & 7.67e-2 & 1.35 \\
                              & $2p$ & 21.00 & 1.50e-6 & 1.83 \\ \hline
    \end{tabular}
    \caption{Aggregated power increase, average gradient variance, and average computation time for all four cases.}
    \label{tab:cases_results}
\end{table}

Table~\ref{tab:cases_results} further reports $\Delta P$, $\operatorname{Var}\!\big(\widehat{\partial\Phi/\partial \gamma_n}\big)$, and $t_\text{compute}$ for all four cases. In contrast to the greedy setting, the controlled settings show substantial increases in wind farm power production, which further shows the effectiveness of the proposed distributed cooperative online feedback optimization method. Moreover, Table~\ref{tab:cases_results} reveals that adopting the $2p$ estimator yields lower variance and higher wind farm-level energy gain than that of the $1p$ estimator while inducing greater computational time. This trend, which is consistent with existing findings~\cite{li2023survey}, indicates a trade-off must be made between the quality of the estimated gradient and the computational effort. Nevertheless, the effectiveness of the proposed distributed cooperative online feedback optimization framework is validated.

\section{Conclusion} \label{sec:conclusion}
This paper proposed a distributed cooperative online feedback optimization framework, applied to FOWF turbine repositioning control. This framework controls dynamic systems using a steady-state input-output mapping that incorporates real-time measurements as feedback. To achieve cooperative control objectives, the aggregated cost is formulated as the sum of local costs. By defining neighbors as agents whose performance is physically coupled, we show that the partial derivative of the aggregated cost with respect to one agent's input reduces to that agent's own sensitivity term and the sensitivity of its input to its neighbors' performance. These sensitivity terms
can then be estimated in a distributed manner by using the agent's own measurements and communication with its neighbors based on a bandit feedback gradient estimator. Subsequently, the control action can be updated using projected gradient descent. 

We applied the framework to FOWF turbine repositioning control and validated it in the dynamic wind farm simulator. Simulation results across array and non-array configurations under both steady and time-varying wind reveal that using the proposed framework increased farm power output by $8$ to $30\%$ over the greedy baseline, while keeping the dynamic regret sublinear and per-step computation near one second. The two-point bandit estimator consistently reduced gradient variance and yielded higher farm-level power improvement at a modest increase in computation time. 

Future work will investigate partitioning techniques to better define the neighbor sets to further enhance the efficiency of the proposed method.


\bibliographystyle{IEEEtran}
\bibliography{ref}

\end{document}